\documentclass{IEEEtran}
\IEEEoverridecommandlockouts
\def\BibTeX{{\rm B\kern-.05em{\sc i\kern-.025em b}\kern-.08em
		T\kern-.1667em\lower.7ex\hbox{E}\kern-.125emX}}
\usepackage{amssymb}
\usepackage{amsmath}
\usepackage[symbol]{footmisc}

\usepackage{graphicx}
\usepackage{amsthm}
\usepackage{hyperref}
\usepackage[ruled,vlined]{algorithm2e}
\usepackage{textcomp}
\usepackage{xcolor}
\usepackage{subcaption}
\usepackage{bbold}
\usepackage{mathrsfs}
\usepackage[mathscr]{euscript}
\usepackage{cancel}

\usepackage[inline,nomargin,index,marginclue,draft]{fixme}
\usepackage{url}
\usepackage{tabularx}
\usepackage{enumitem}
\newtheorem{theorem}{Theorem}

\newtheorem{definition}{Definition}

\AtBeginDocument{%
	\providecommand\BibTeX{{%
			Bib\TeX}}}

\makeatletter
\def\endthebibliography{%
	\def\@noitemerr{\@latex@warning{Empty `thebibliography' environment}}%
	\endlist
}
\makeatother

\ifCLASSINFOpdf
\else
\fi
\begin{document}

\title{\huge{Analogical Reasoning Between Concept Lattices for Safety-Critical Knowledge Transfer}}

\author{{Nikhil Vijay Naik, Yvonne Fonken and Peggy Wu$^{1}$ \thanks{$^{1}$Nikhil Vijay Naik (nikhilvijay.naik2@rtx.com), Yvonne Fonken and Peggy Wu are with the RTX Technology Research Center, East Hartford, Connecticut, USA. This work was supported by the RTX Corporation.}}
}

\maketitle
\thispagestyle{empty}
\begin{abstract}
Maintenance and certification processes for cyber-physical systems have relied on knowledge encoded in natural language standards and operating procedures. However, transferring this knowledge across domains remains informal and error-prone, particularly when involving safety-critical refinement constraints.

To address this challenge, we present an \emph{analogical reasoning} method that leverages large language models to parse natural language text into structured \emph{concept lattices}  that encode refinement relations among concepts. Given source and target domains modeled as concept lattices, we design an algorithm to map analogous subregions in the lattices. Starting from concept (node)-level correspondences, identified using embedding-based semantic similarity, our algorithm finds matching regions using a novel quantitative score that jointly captures semantic and structural similarity. Our algorithm is designed to enforce refinement consistency while permitting user-tunable weighting of semantic and structural information for greater interpretability. We evaluate our approach on an example and a case study mapping an airborne software assurance process to a functional safety certification process for automotive software.

\end{abstract}

\section{Introduction}~\label{sec:Introduction}
Safety-critical cyber-physical systems, such as airborne platforms or vehicles, undergo rigorous design, certification, operation, and maintenance activities throughout their life cycle for safety and reliability~\cite{NASAsystemsEnggHandbook, INCOSESEH2023}. Decades of experience and accumulated domain knowledge have led to development of artifacts such as technical manuals, operating procedures and standards to govern the life cycle, e.g., DO-178C for avionics software~\cite{RTCADO178C} or ISO-26262 for automotive software~\cite{ISO26262}.

Although these resources, e.g., standards or operating procedures, have demonstrated practical success and widespread adoption in industry~\cite{Holloway2015Explicate}, their interpretation, adaptation, and application remain complicated and time-consuming, requiring specialized expertise. In particular, the turnaround time for  certification of new platforms may be further prolonged due to the complex nature of compliance activities and limited availability of experts with the required domain knowledge and  experience~\cite{GAO2014AviationWorkforce, NASASWEHB2022}. Shortcomings in the execution or oversight of safety-critical procedures could allow undetected flaws to persist throughout the system life cycle, potentially contributing to catastrophic outcomes~\cite{NTSB2020Boeing737MAX}. These challenges may be further exacerbated for next-generation systems, e.g., eVTOL aircraft or UAVs, for which existing best practices and standards may require significant adaptations to provide adequate assurance~\cite{EASA2024, zhao2022formal}.

Consequently, efficient design, maintenance (MRO) and certification activities require novel methods to accelerate the acquisition, reuse, and transfer of safety-critical domain knowledge to support practitioners throughout the life cycle. %
They can also facilitate the adaptation of certification processes for novel systems by systematically identifying transferable assurance patterns across domains.

One possible approach to address this issue is to develop algorithmic methods for knowledge transfer. Among existing paradigms~\cite{RussellNorvig2021AIMA,Pan2010TransferLearning}, \emph{analogical reasoning} identifies structural and relational correspondences between a known \emph{source} domain and a novel \emph{target} domain, represented in an appropriate formalism~\cite{Gentner1983Structure}. In particular, \emph{Formal Concept Analysis} (FCA) is a knowledge representation paradigm that distills unstructured knowledge into set-theoretic concepts, which are then organized into \emph{concept lattices} for rigorous analysis~\cite{GanterWille1999}. Unlike pre-specified ontological categorizations or predefined knowledge graph-based formalisms, FCA derives ontolgies and concepts from data, allowing domain structure to emerge bottom-up. Although analogical reasoning over concept lattices has been explored~\cite{BarbotMicletPrade2019}, application of FCA to process knowledge transfer  remains an open problem.

We address this challenge by introducing a neurosymbolic method for analogical reasoning. We leverage large language models (LLMs)~\cite{vaswani2017attention} to scalably extract tabular representations, called \emph{formal contexts}, from natural language information. Formal contexts can be transformed into lattices using rule-based algorithms~\cite{GanterWille1999}. We exploit lattice refinement to 
rigorously check and repair inconsistencies in the context derived by the LLM.  
Intuitively, these refinement relationships between concepts may reflect the intended ordering of stages in a technical manual, or implicit hierarchies in a standard. We cast the analogy derivation problem as a mapping between the source and target lattices. We build the mapping by first leveraging a pre-trained neural language model~\cite{devlin2019bert}  to compute semantic similarity between node pairs in the respective lattices. The highest-scoring pairs are selected  as \emph{seeds}, i.e., starting points for constructing matching regions. Then, we construct larger analogies by designing a \emph{seeded matching} algorithm to identify analogous regions around the seeds. 
Our algorithm enforces refinement constraints by construction, in addition to relying on a novel similarity score which jointly captures and generalizes \emph{structural} and \emph{semantic} similarity criteria. This facilitates more interpretable analogies between heterogeneous domains with different vocabularies, while retaining structural consistency in the mappings.
Our contributions can be summarized as follows: 

\begin{itemize}
    \item We model natural language domains with concept lattices to encode and analyze safety-critical ordering constraints in process knowledge through refinement relations. 
    \item We formulate analogy construction as a  matching problem between the source and target lattices. To find matching regions, we design a refinement-preserving algorithm based on a novel score that generalizes structural and semantic similarity criteria. 
    \item We demonstrate our method on a running example and on a case study derived from systems certification processes.
\end{itemize}
%

\section{Background and Related Work}~\label{sec:background}
In this section, we review background and related work on analogical reasoning and formal concept analysis. 

\subsection{Analogical Reasoning}~\label{subsec:analogical-reasoning-background}
Analogical reasoning identifies correspondences between two domains, enabling knowledge transfer through shared relational structures and semantics~\cite{gentner2017analogical}.

Symbolic approaches to analogy construction represent source and target domains by casting it as a structure-mapping problem over relational graphs~\cite{Gentner1983Structure, falkenhainer1989structure}. However, these approaches depend on manually constructed representations and explicit relational encodings, making them sensitive to the quality of the underlying graphs.
A complementary symbolic approach considers \emph{analogical proportions}, which derive correspondences between concepts organized in a formal representation~\cite{BarbotMicletPrade2019}. In this work, FCA provides a rigorous algebraic paradigm for organizing and analyzing interrelated concepts. However, these primarily focus on correspondences between individual concepts and do not capture analogical correspondences across source and target lattices. This limits their applicability to procedures, where analogical transfer must account not only for individual concepts but also for the relational dependencies that determine the context.

The success of LLMs in natural language processing has motivated their application to analogical reasoning~\cite{webb2023emergent}. While LLMs enable scalable, automated processing, they may face challenges in providing verifiable reasoning and explicitly chaining refinement relationships that characterize procedural knowledge~\cite{stechly2024chain}.
In this paper, we introduce a \emph{neurosymbolic} approach that combines the structural verifiability of lattice-based analogical reasoning with the semantic capabilities of neural language models. We leverage LLMs to parse procedural knowledge, then organize it into concept lattices to  explicitly encode hierarchical relationships. 
Analogy construction can then be cast as a matching problem between the source and target lattices.%
\subsection{Formal Concept Analysis}~\label{subsec:fca-background}
Formal concept analysis (FCA) is a knowledge representation paradigm that derives and organizes concepts hierarchically from object–attribute relationships, enabling reasoning over  dependencies and refinements between concepts~\cite{GanterWille1999}. FCA is founded on the notion of concept lattices, which are defined on a \emph{formal context}, i.e., a triple $\mathcal{K}=(G,M,I)$. $G$ is a set of \emph{objects}, $M$ is a set of \emph{attributes}. These objects and attributes, for instance, may be sourced from technical terms in natural language documents. $I \subseteq G \times M$ is an incidence relation that indicates \emph{possession}, i.e., which object possesses which attributes. For a set of objects $A \subseteq G$ and a set of attributes $B \subseteq M$, we define the \emph{derivation} operators as $A'=\{m\in M \mid \forall g\in A,\ (g,m)\in I\}$ and $B'=\{g\in G \mid \forall m\in B,\ (g,m)\in I\}$. Intuitively, the derivation operators map object sets to their shared attributes and attribute sets to their supporting objects, i.e., constitute a \emph{Galois connection} between object and attribute sets~\cite{DeneckeErneWismath2004, naik2024contract}. A \emph{concept} of $\mathcal{K}$ is a pair $(A,B)$, where $A$ is called the \emph{extent} and $B$ is called the \emph{intent}, satisfying  $A'=B $ and $ B'=A$. 

The set of all concepts of $\mathcal{K}$ forms a \emph{concept lattice}
$\mathcal{L}(\mathcal{K}) \break =(\mathcal{C},\preceq)$, where $\mathcal{C}$ denotes the set of concepts. We define a partial order relation $\preceq$ given by
$(A_1,B_1)\preceq(A_2,B_2) \leftrightarrow A_1\subseteq A_2$, or equivalently, $B_2\subseteq B_1$ to capture the hierarchical relationships between concepts. In a procedural domain, concepts lower in the lattice represent more constrained operating conditions, whereas concepts situated at a higher level represent increasingly general operating conditions. Further details may be found in the literature~\cite{GanterWille1999}.

\section{Constructing concept lattices from natural language information}~\label{sec:LLMs-for-distiling}
\begin{figure}
    \centering
    \includegraphics[width=\linewidth]{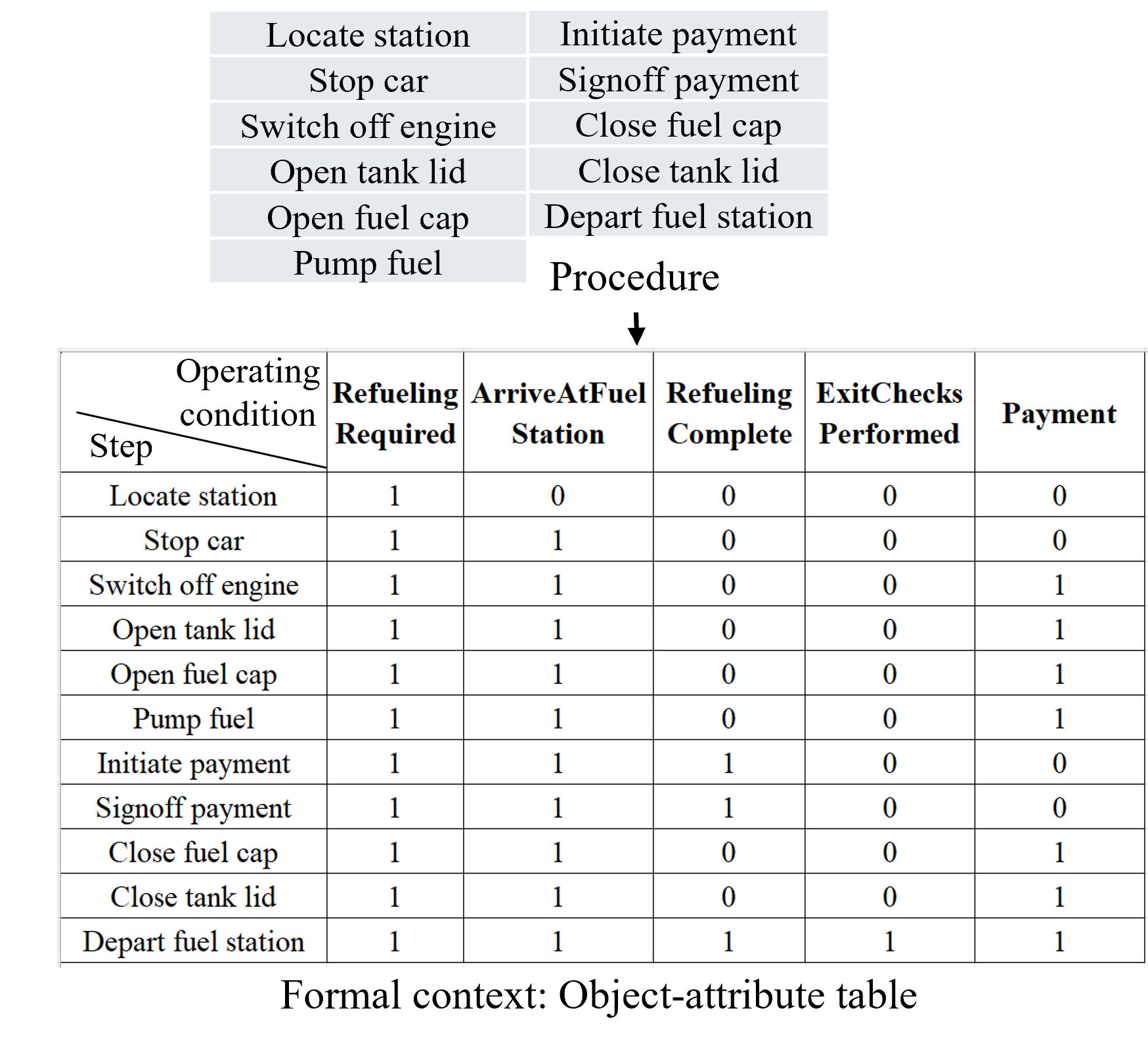}
    \caption{Illustration of a procedural sequence and its formal context extracted with LLMs.}
    \label{fig:refueling-example}
\end{figure}
We begin designing our framework, which facilitates a user to leverage existing knowledge for mapping concepts across domains. We introduce a motivating example for illustration. 

Given a user familiar with the procedure for refueling a vehicle, we identify and transfer structural correspondences between this refueling procedure and the procedure of changing the engine oil. We first consider the \emph{source} domain, namely, the refueling procedure, comprising the 11-step sequence shown in Figure~\ref{fig:refueling-example}. In remainder of this section, we transform  this natural language description into a lattice. 

Our method first abstracts natural language domains into a structured formal context for rigorous analysis. We extract a formal context from procedural information by parsing it into objects, attributes, and their incidence relationships using an LLM. For the domain introduced in Figure~\ref{fig:refueling-example}, we use an off-the-shelf LLM model to extract a formal context, given in  Figure~\ref{fig:refueling-example}. Our prompt instructs the LLM to represent procedural steps as objects, identify the operational conditions governing their applicability as attributes, and generate the corresponding object-attribute incidence relation. As an illustration, the extracted formal context $\mathcal{K}$ in Figure~\ref{fig:refueling-example} identifies that if the operational condition $\text{Arrive At Fuel Station}$ is satisfied, then, the step $\text{Locate fuel station}$ is inapplicable, whereas remaining refueling steps such as $\text{Stop car}$, $\text{Switch off engine}$, $\ldots$, $\text{Depart fuel station}$ are applicable. 

\begin{figure}[t]
    \centering

    \begin{subfigure}[b]{0.48\columnwidth}
        \centering
    \includegraphics[height=4cm]{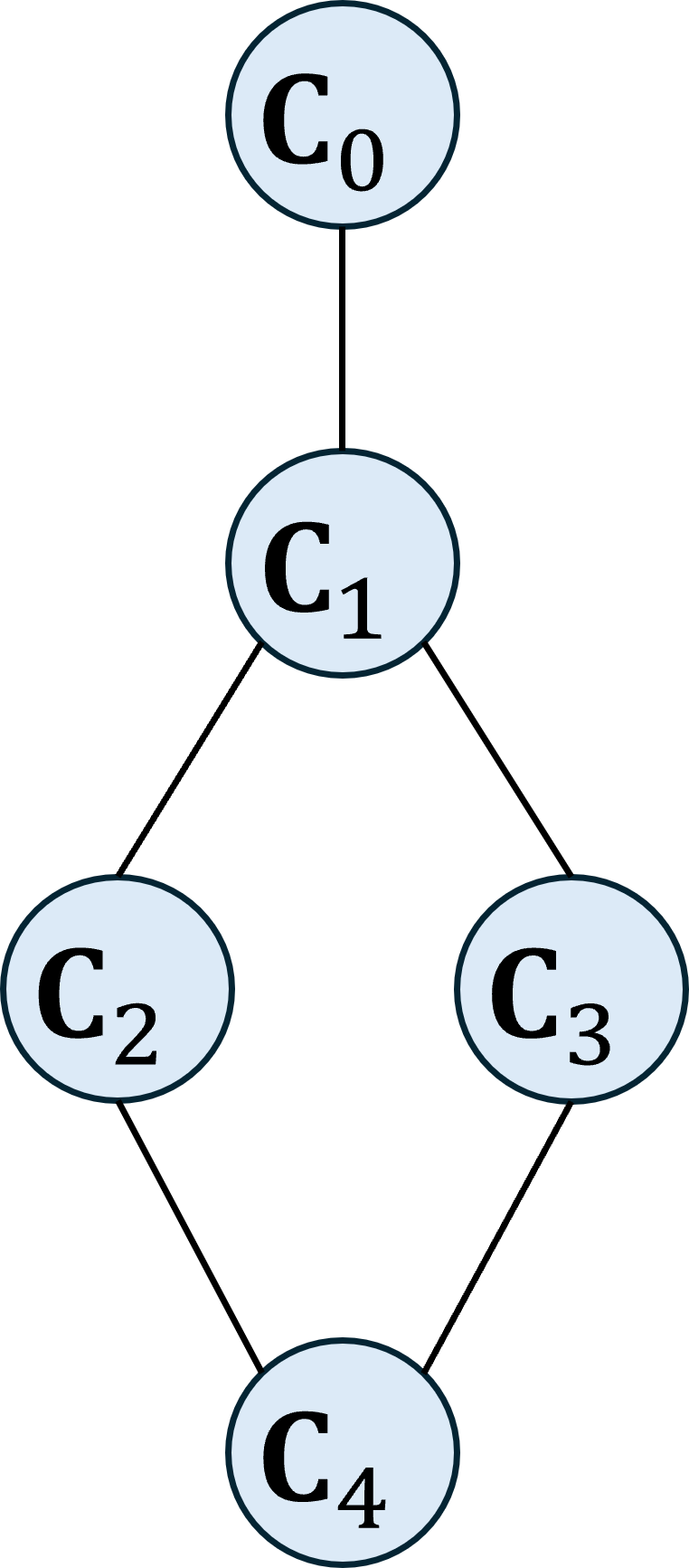}
    \caption{Concept lattice representation for the refueling context.}
    \label{fig:refueling-lattice}
    \end{subfigure}
    \hfill
    \begin{subfigure}[b]{0.48\columnwidth}
        \centering
        \includegraphics[height=4cm]{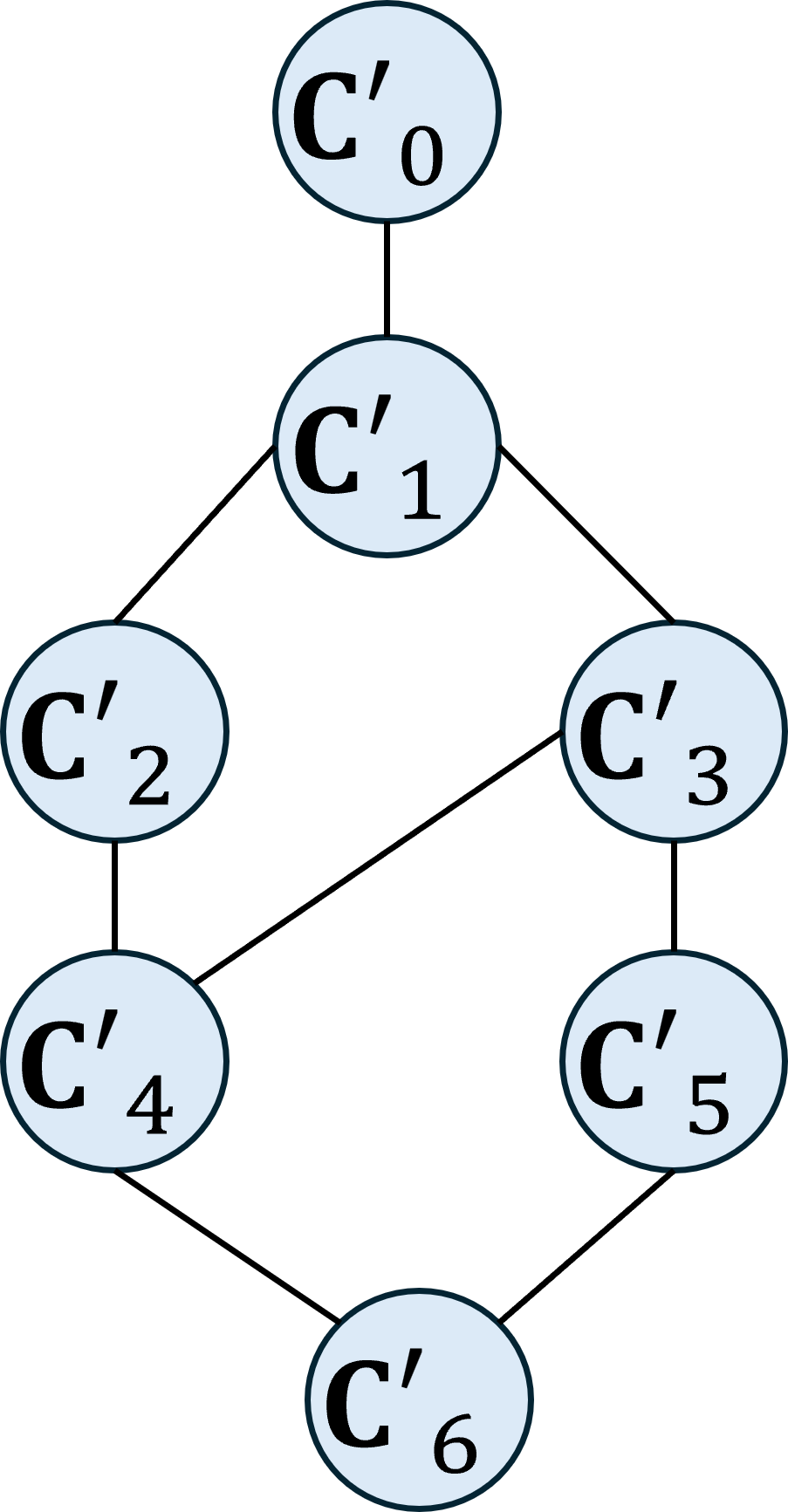}
        \caption{Concept lattice representation for the oil change context.}
        \label{fig:oil-change-lattice}
    \end{subfigure}
    \caption{Source and target lattices for the running example.}
    \label{fig:lattices-running-example}
\end{figure}

Next, we transform the formal context $\mathcal{K}$ in Figure~\ref{fig:refueling-example}, into a concept lattice $\mathcal{L} = (\mathcal{C}, \preceq)$. $\mathcal{K}$ is defined by the set of objects $G$, i.e., the set of procedural steps, and the set of attributes $M$, i.e., the set of operating conditions which support these steps. We begin by initializing $\mathcal{C} = \emptyset$. Consider a subset of objects $A_0 \subseteq G$, e.g., $A_0 = \{\text{Close fuel cap}, \text{Close tank lid}\}$. Its derivation (see Section~\ref{subsec:fca-background}) is $A_0' = \{m \in M \:\:  |  \:\: \forall g \in A_0, (g, m) \in I\}$. 
Intuitively, $(g, m) \in I$ if and only if the element $(g, m)$ in the table shown in Figure~\ref{fig:refueling-example} is equal to $1$. We compute $A_0' = \{\text{Refueling Required}, \text{Arrive At Fuel Station}, \text{Payment}\}$. Similarly, we find $A_0'' = (A_0')' = \{\text{Switch off engine}, \break \text{Open tank lid},  \text{Open Fuel cap},  \text{Pump fuel}, \text{Close fuel cap}, \break\text{Close tank lid}, \text{Depart fuel station}\}$. Note that $(A_0'')' = A_0'$, hence we arrive at a \emph{fixed point}~\cite{naik2024contract, cousot2021principles}. We obtain a concept $\mathbf{C} = (A, B)$, where $A = (A_0')'$ is the extent and $B = A_0'$ is the intent. Finally, we increment $\mathcal{C}$ with $\mathcal{C} \leftarrow \mathcal{C} \cup \{\mathbf{C}\}$. We follow a similar sequence for all other subsets of $G$ to obtain the overall set $\mathcal{C}$. 

Next, we organize the set of concepts into a lattice. Given the concept set $\mathcal{C}=\{\mathbf{C}_{1}=(A_1,B_1),\ldots,\mathbf{C}_{n}=(A_n,B_n)\}$, we first identify the %
concepts with the largest and smallest attribute sets, $B_\bot=\big(\bigcup_{i=1}^{n} B_i\big)'' $ and $  B_\top=\bigcap_{i=1}^{n} B_i$. We then recursively construct the remaining lattice using the partial order relation $\preceq$. Since $\mathbf{C}_1 \preceq \mathbf{C}_2 $ if and only if $B_2 \subseteq B_1$, moving upward in the lattice corresponds to progressively reducing the attribute set. Starting from $\mathbf{C}_\bot$, we recursively connect concepts according to this ordering until the top concept $\mathbf{C}_\top$ is reached. We obtain the lattice $\mathcal{L}$ shown in Figure~\ref{fig:refueling-lattice} for the context introduced in Figure~\ref{fig:refueling-example}.

Note that the concept derived above corresponds to the node $\mathbf{C}_2$, which is \emph{refined} by node $\mathbf{C}_4$. As shown in Figure~\ref{fig:refueling-lattice}, $\mathbf{C}_2$ represents a scenario where, \emph{if} all conditions in the set $\{\text{Refueling Required}, \text{Arrive At Fuel Station}, \text{Payment}\}$ are satisfied, \emph{then}, the set of permissible steps is $A = \{\text{Switch off engine}, \text{Open tank lid}, \ldots, \text{Depart fuel station}\}$. Instead, $\mathbf{C}_{4}$ represents a more restricted situation, where additional conditions are satisfied. Consequently, the set of permissible steps reduces to $\{\text{Depart fuel station}\}$. 
Lattices %
provide a syntactic mechanism for validating the formal context derived using LLMs. Since the lattice structure is induced directly by the object-attribute relation, unexpected refinement relationships may signify potential inconsistencies in the formal context, which can be used to generate feedback, enabling the LLM to repair the extracted incidence relation. 

\begin{figure}
    \centering
    \includegraphics[width=\linewidth]{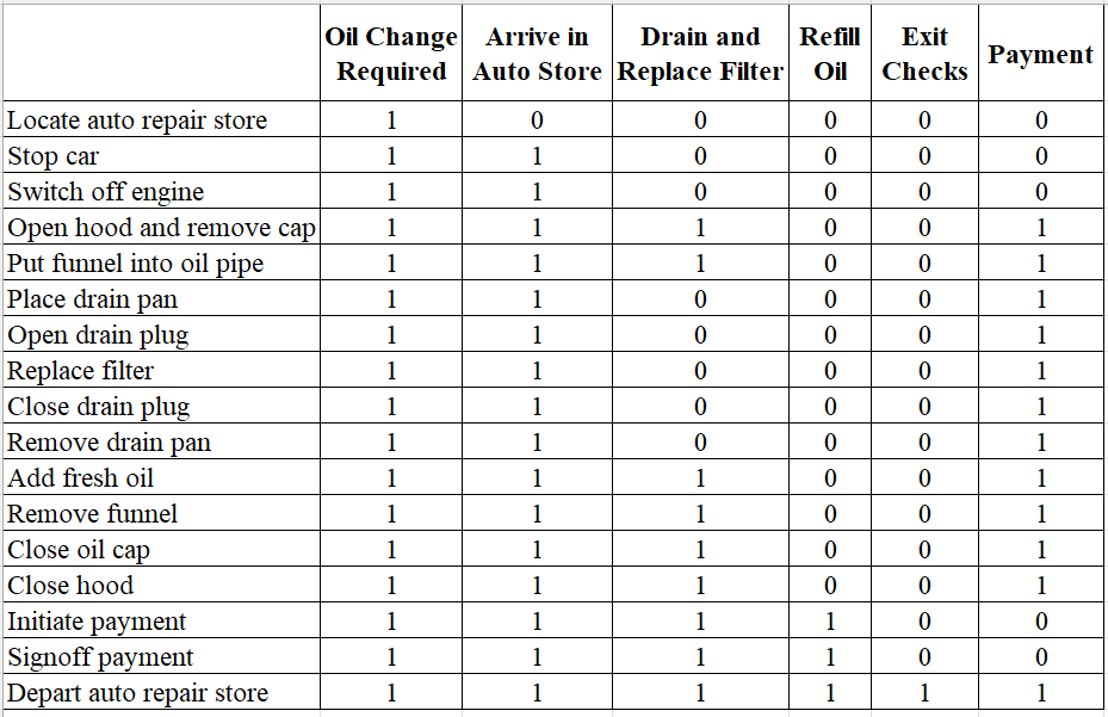}
    \caption{Illustration of a formal context for changing the engine oil of a vehicle.}
    \label{fig:oil-change-example}
\end{figure}

We now introduce the corresponding \emph{target} domain, namely, the procedure of changing the engine oil of a vehicle. The object-attribute table for this procedure is shown in Figure~\ref{fig:oil-change-example}. Using the previous developments, we obtain the lattice $\mathcal{L}'$ in Figure~\ref{fig:oil-change-lattice}. 
In Section~\ref{sec:sub-isomorphism}, we introduce a procedure to map these source and target lattices for analogy construction.

\section{Matching-based analogy construction}~\label{sec:sub-isomorphism}
In this section, we map the source and target lattices for analogy construction. As a first step, we identify candidate correspondences between individual nodes in the source and target lattices based on semantic similarity. These node-wise pairings serve as \emph{seeds} to construct larger matching regions. 

\subsection{Node-wise correspondences with semantic similarity}~\label{subsec:BERT-similarity-node-matchings}
In this section, we construct a set of one-to-one correspondences between nodes in the lattices that represent semantically similar concepts. We employ a pre-trained neural language model based on Bidirectional Encoder Representations from Transformers (BERT)~\cite{devlin2019bert}, namely, Sentence-BERT (SBERT) models, which are pre-trained on large text corpora and fine-tuned to produce \emph{sentence embeddings}. These embeddings map natural language sentences to dense numerical vectors and quantify \emph{cosine similarity} between these embeddings, denoted $w$. By definition, $w \in [-1, 1]$, with larger values indicating greater semantic alignment. For instance, in Figure~\ref{fig:lattices-running-example}, the Sentence-BERT model \texttt{all-mpnet-base-v2} produces $w_{00} = 0.626$ between $\mathbf{C}_0$ and $\mathbf{C}'_{0}$. 

We leverage cosine similarity to establish node-wise correspondences using the \emph{mutual nearest neighbor} (MNN) approach. Let the source and target lattices contain $m$ and $n$ nodes, respectively. We construct a similarity matrix $W=[w_{uv}]_{m\times n}$, where each $w_{uv}$ denotes the cosine similarity between source node $\mathbf{C}_u$ and target node $\mathbf{C}'_v$. For each source node, we identify its most similar target node by computing $\arg\max_v(w_{uv})$, $\forall u\in\{1,\ldots,m\}$, and similarly identify the most similar source node for each target node by computing $\arg\max_u(w_{uv})$, $\forall v\in\{1,\ldots,n\}$. A pair of nodes $(\mathbf{C}_{u^*},\mathbf{C}'_{v^*})$ is considered a correspondence if the two nodes are mutual nearest neighbors; that is, if $u^* \in \{1, \ldots, m\}$ and $ v^* \in \{1, \ldots, m\}$ are such that $\arg\max_v(w_{u^*v})=v^*$ and $\arg\max_u(w_{uv^*})=u^*$. We collect these mutually consistent pairs into a set of \emph{seed pairs}. For any pair of non-empty, finite-sized source and target lattices, the MNN-based procedure is guaranteed to identify at least one mutually consistent seed pair, as shown below.

\begin{theorem}~\label{thm:MNN-guarantee}
    Let $\mathcal{L}$ and $\mathcal{L}'$ be two nonempty lattices with $m$ and $n$ nodes respectively. Then, there exists a $u^* \in \{0, \ldots, m-1\}$ and $v^* \in\{0, \ldots, n-1\}$ such that $\arg\max_v(w_{uv}) = v^*$ and $ \arg\max_u(w_{uv}) = u^*$. That is, if the source and target lattices are nonempty, then, the MNN algorithm returns at least one candidate node correspondence. 
\end{theorem}
\begin{proof}
    Without loss of generality, we consider the case where the similarity matrix $W=[w_{uv}]$ has a unique maximum entry. Let
    $w_{u^*v^*} = \max_{u,v} w_{uv}$ where $(u^*,v^*) = \arg\max_{u,v} w_{uv}$. Since $w_{u^*v^*}$ is the unique global maximum, it is also the maximum entry in both row $u^*$ and column $v^*$. Hence, $v^* = \arg\max_j w_{u^*v}, \quad
u^* = \arg\max_u w_{uv^*}$. Therefore, $(\mathbf{C}_{u^*}, \mathbf{C}'_{v^*})$ is a pair of mutual nearest neighbors which by definition constitutes a node correspondence.
\end{proof}

\begin{figure}
    \centering
    \includegraphics[width=0.5\linewidth]{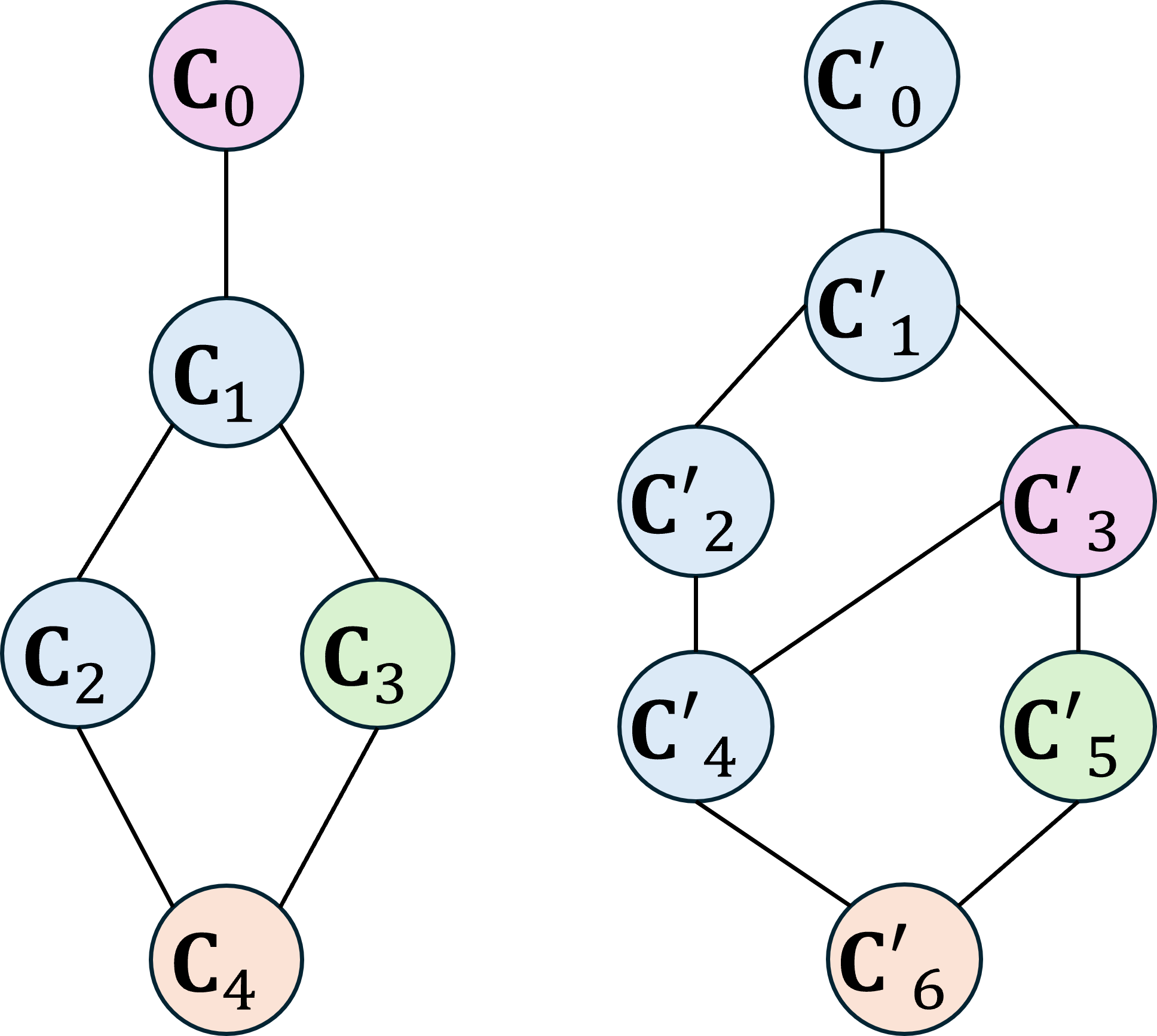}
    \caption{Illustration of corresponding nodes identified by the MNN-based algorithm.}
    \label{fig:node-matching-running-example}
\end{figure}

Intuitively, Theorem~\ref{thm:MNN-guarantee} guarantees that the graph-matching procedure always has a nonempty initialization.
We conclude this section by computing $W$ for the lattices $\mathcal{L}_{r}$ and $\mathcal{L}_{o}$ to obtain the node-wise correspondences illustrated in Figure~\ref{fig:node-matching-running-example}. We observe that $\mathbf{C}_4$ in $\mathcal{L}$ is paired with $\mathbf{C}'_6$ in $\mathcal{L}'$ (highlighted in orange), $\mathbf{C}_3$ in $\mathcal{L}$ corresponds to $\mathbf{C}'_5$ in $\mathcal{L}'$ (green), and $\mathbf{C}_0$ in $\mathcal{L}$ corresponds to  $\mathbf{C}'_3$ in $\mathcal{L}'$ (purple).  
In the next section, we extend these seed analogies by finding larger matching regions in the source and target lattices. 

\subsection{Lattice alignment with graph matching}~\label{subsec:isomosphism-construction}
In this section, we construct a set of mappings between non-overlapping subsets of nodes in each lattice. %
Intuitively, we build on the set of seed pairs $\mathcal{S} = \{(\mathbf{C}_{s, 1}, \mathbf{C}'_{s, 1}), \ldots, (\mathbf{C}_{s, k}, \mathbf{C}'_{s, k})\}$ identified in Section~\ref{subsec:BERT-similarity-node-matchings} to construct a set of 
matching, non-overlapping \emph{regions} around each pair. We begin by formally defining a neighboring region of a seed pair, which is used to define a matching region. 

\begin{definition}[Neighboring region]~\label{def:neighboring-region}
    Consider the lattices $\mathcal{L} = (\mathcal{C}, \preceq)$ and $\mathcal{L}' = (\mathcal{C}', \preceq)$. Given a set of seed pairs $\mathcal{S} = \{(\mathbf{C}_{s, 1}, \mathbf{C}'_{s, 1}), \ldots,   (\mathbf{C}_{s, k}, \mathbf{C}'_{s, k})\}$, where $\mathbf{C}_{s, 1} \ldots, \mathbf{C}_{s, k} \in \mathcal{C}$ and $\mathbf{C}'_{s, 1} \ldots, \mathbf{C}'_{s, k} \in \mathcal{C}'$, a neighboring region of $(\mathbf{C}_{s, j}, \mathbf{C}'_{s, j})$, denoted $R_j, 1 \le j \le k$, is a partial bijection (i.e., a one-to-one relation) $R_j \subseteq \mathcal{C} \times \mathcal{C}'$, such that
    \begin{enumerate}
    \item  If $R_j$ is nonempty, $(\mathbf{C}_{u, 0} := \mathbf{C}_{s, j}, \mathbf{C}'_{v, 0} := \mathbf{C}'_{s, j}) \in R_j$. That is, any nonempty $R_j$ contains the $j^{th}$ seed pair. 
    \item Every node in each nonempty $R_j$ is connected to its corresponding seed by a path that remains entirely within $R_j$. Formally, for every
$(\mathbf{C}_{u}, \mathbf{C}'_{v}) \in R_j$ , there exists a path from
$\mathbf{C}_{u,0}$ to $\mathbf{C}_{u}$ whose vertices are all contained in
$R_j^{U}$, and a path from $\mathbf{C}'_{v,0}$ to
$\mathbf{C}'_{v}$ whose vertices are all contained in $R_j^{V}$. Here, $R_j^{U} := \{\mathbf{C}_{u} : (\mathbf{C}_{u}, \mathbf{C}'_{v}) \in R_j\}$ and $R_j^{V} := \{\mathbf{C}'_{v} : (\mathbf{C}_{u}, \mathbf{C}'_{v}) \in R_j\}$ are the \emph{projections} of  $R_j := \{(\mathbf{C}_{u, 0}, \mathbf{C}'_{v, 0}), \ldots, (\mathbf{C}_{u, J}, \mathbf{C}'_{v, J})\}$. 
\item $R_j^{U}$ and $R_j^{V}$ are such that $R_j^{U} \cap R_l^{U} = \emptyset$ and $R_j^{V} \cap R_l^{V} = \emptyset$ for any $j \neq l$.
   \item $\forall \: (\mathbf{C}_{u},\mathbf{C}_{v}) \in R_j$, $dist(\mathbf{C}_{u, 0}, \mathbf{C}_{u}) = dist(\mathbf{C}_{v, 0}, \mathbf{C}_{v})$, where $dist(\mathbf{C}_{u, 0}, \mathbf{C}_{u})$ is the \emph{distance}, i.e., length of the shortest path connecting $\mathbf{C}_{u, 0}$ and $\mathbf{C}_{u}$. 
   \item $\forall (\mathbf{C}_{u}, \mathbf{C}_{v}) \in R_j$ with $\mathbf{C}_{u} \neq \mathbf{C}_{u, 0}$ and $\mathbf{C}_{v} \neq \mathbf{C}_{v, 0}$, exactly one among the following relationships must hold: (1) $\mathbf{C}_{u} \preceq \mathbf{C}_{u, 0}$ and $\mathbf{C}_{v} \preceq \mathbf{C}_{v, 0}$ or (2) $\mathbf{C}_{u, 0} \preceq \mathbf{C}_{u}$ and $\mathbf{C}_{v, 0} \preceq \mathbf{C}_{v}$. That is, refinement between the seeds and a matched pair of nodes must hold in the same direction.
\end{enumerate}
\end{definition}

 We leverage Definition~\ref{def:neighboring-region} to formally define the notion of \emph{matching regions} in the pair of lattices $\mathcal{L}$ and $\mathcal{L}'$. To define matching regions, we first introduce a quantitative similarity score between nodes in $\mathcal{L}$ and $\mathcal{L}'$.

\begin{definition}
    Consider the lattices $\mathcal{L} = (\mathcal{C}, \preceq)$ and $\mathcal{L} = (\mathcal{C}', \preceq \nobreak )$. Given $\mathbf{C}_{u} \in \mathcal{C}$ and $\mathbf{C}'_{v} \in \mathcal{C}'$, the \emph{similarity score} between these nodes is given by: 
    \begin{equation}~\label{eq:similarity-score}
    \sigma(\mathbf{C}_{u}, \mathbf{C}'_{v}) := \lambda e^{-\lambda \cdot (d_u - d_v)^2} + (1-\lambda)w_{uv}
\end{equation}
    where, $d_u$ and $d_v$ are the \emph{degrees} of $\mathbf{C}_{u}$ and $\mathbf{C}'_{v}$ (i.e., the number of edges connected to the respective nodes). $w_{uv}$ is the cosine similarity, and $\lambda \in [0,1]$ is a user-tunable parameter. 
\end{definition}
Note that for any $\mathbf{C}_{u}, \mathbf{C}'_{v}$,  $\sigma(\mathbf{C}_{u}, \mathbf{C}'_{v})\in [-1, 1]$. We now define matching regions of $\mathcal{L}$ and $\mathcal{L}'$.

\begin{definition}[Matching regions]~\label{def:matched-regions}
    Let $\mathcal{L}, \mathcal{L}'$ and $\mathcal{S}$ be as in Definition~\ref{def:neighboring-region}. We call $R_1, \ldots, R_k$ \emph{matching regions}, if (1) Each $R_j$ is a neighboring region of seed pair $(\mathbf{C}_{s, j}, \mathbf{C}'_{s, j})$ and (2) Every $(\mathbf{C}_{u}, \mathbf{C}'_{v}) \in R_j$ satisfies $\sigma(\mathbf{C}_{u}, \mathbf{C}'_{v}) \geq \tau$,  where $\tau$ is a user-defined threshold. 
\end{definition}
Intuitively, $\lambda$ in~\eqref{eq:similarity-score} moderates \emph{structural} and \emph{semantic} contributions to the similarity score to identify matching regions. For instance, $\sigma$ generalizes semantic similarity criteria, because when $\lambda = 0$, then $\sigma$ reduces to the cosine similarity between $\mathbf{C}_{u}$ and $\mathbf{C}'_{v}$. We introduce the following result, which shows that~\eqref{eq:similarity-score} generalizes structural criteria for constructing matching regions, e.g., requiring similar nodes to have the same degree (number of edges connected to each node). 
\begin{theorem}~\label{thm:threshold-selection-theorem}
    Let $\mathcal{L}, \mathcal{L}'$, $\mathcal{S}$ be as above and $R_1, \ldots, R_k$ be matching regions of $\mathcal{L}$ and $\mathcal{L}'$. Suppose the parameters in~\eqref{eq:similarity-score} are set to $\lambda =1$ and $\tau >1/e \approx 0.367$. Then, for any $j \in \{1, \ldots, k\}$, a pair $(\mathbf{C}_{u}, \mathbf{C}'_{v}) \in R_j$ only if $d_u = d_v$. %
\end{theorem}
\begin{proof}
Because $\lambda = 1$, we obtain $\sigma(\mathbf{C}_{u}, \mathbf{C}'_{v}) = e^{-(d_u-d_v)^2}$. Note that $d_u, d_v$ are non-negative integers. Therefore, if $d_u \neq d_v$, $(d_u - d_v)^2 \geq 1$, so $\sigma(\mathbf{C}_{u}, \mathbf{C}'_{v}) \le e^{-1} = 0.367 < \tau$. That is, $(\mathbf{C}_{u}, \mathbf{C}'_{v})$ cannot satisfy Definition~\ref{def:matched-regions} if $d_u \neq d_v$. Thus, given $\lambda = 1$ and $\tau > 1/e$, $(\mathbf{C}_{u}, \mathbf{C}'_{v}) \in R_j$ only if $d_u = d_v$.  
\end{proof}

We leverage the above developments to design an algorithm that constructs \emph{maximal} matching regions $R_1^*,\ldots,R_k^*$ around the seed pairs. Algorithm~\ref{algo:maximal-matching-region-algo} initializes each $R_j^*$ as an empty set and performs \emph{seed validation} by checking whether each seed pair $(\mathbf{C}_{s,j},\mathbf{C}'_{s,j})\in\mathcal{S}$ satisfies $\sigma(\mathbf{C}_{s,j},\mathbf{C}'_{s,j})>\tau$. For every valid seed pair, the corresponding region is initialized at the seed and expanded in a breadth-first manner over the two lattices. At each iteration, the frontier nodes $\varphi_j$ and $\varphi'_j$ are identified using $\textit{expand-frontier}(R_1,\ldots,R_k;R_j^U)=\left(\bigcup_{\mathbf{C}\in R_j^U}N_{\mathcal{L}}(\mathbf{C})\right)\setminus\left(\bigcup_{i=1}^{k}R_i^U\right)$, where $N_{\mathcal{L}}(\mathbf{C})$ denotes the neighbors of $\mathbf{C}$ in $\mathcal{L}$. A similar definition of $\textit{expand-frontier}(R_1,\ldots,R_k;R_j^V)$ holds for $\mathcal{L}'$. The $\textit{find-best-match}(\varphi_j,\varphi'_j)$ function greedily selects the frontier pair $\mathbf{C}_{u} \in \varphi_j, \mathbf{C}'_{v} \in \varphi'_j$ with the highest similarity score $\sigma(\mathbf{C}_{u}, \mathbf{C}'_{v})$ such that $\sigma(\mathbf{C}_{u}, \mathbf{C}'_{v}) \ge \tau$, subject to the distance and refinement constraints in Definition~\ref{def:neighboring-region}. The selected pair is added to $R_j^*$, and the projections $R_j^U$ and $R_j^V$ are updated accordingly. The algorithm terminates when frontier expansion stops and no admissible pair remains. %
\begin{algorithm}[t]\small
		\DontPrintSemicolon  
		\SetAlgoLined        
		
		\textbf{Input: }{$\mathcal{L}$, $\mathcal{L}'$, $\mathcal{S}$, $\sigma(.,.)$, $\tau$}, \textbf{Output: }{$R_1^*, \ldots, R_k^*$} \;
		
		\BlankLine
        \textbf{Initialization: }
        $\varphi_1 \leftarrow \emptyset,\ldots,\varphi_k \leftarrow \emptyset$, $\varphi'_1 \leftarrow \emptyset,\ldots,\varphi'_k \leftarrow \emptyset$ \;
            // Set of source and target frontier nodes\;
        $R_1^* \leftarrow \emptyset,\ldots,R_k^* \leftarrow \emptyset$
            // Maximal matching regions\;
        
        \BlankLine
        \textbf{Seed Validation: } 
        
        \For{$j \leftarrow 1$ \KwTo $k$}{
            \If{$\sigma(\mathbf{C}_{s,j},\mathbf{C}'_{s,j}) < \tau$}{
                $R_j^* \leftarrow \emptyset$, \: \textbf{continue}\;
            }
            $R_j^{U} \leftarrow \{\mathbf{C}_{s,j}\}$, $R_j^{V} \leftarrow \{\mathbf{C}'_{s,j}\}$, \: 
            $R_j^* \leftarrow \{(\mathbf{C}_{s,j},\mathbf{C}'_{s,j})\}$ \; 
        }
    \BlankLine
   \textbf{Expansion: } 
        %
        \textit{Expandable}$_1$, $\ldots$, \textit{Expandable}$_k$ $\leftarrow$ \textit{True} \;
        \While{\textit{Expandable}$_1 \vee \ldots \vee$ \textit{Expandable}$_k$ }
        {
            \For{$j \leftarrow 1$ \KwTo $k$}
            {
             \If{$R_j^*=\emptyset$}{
                \textit{Expandable}$_j$ $\leftarrow$ \textit{False}, \: 
                \textbf{continue}\;
            }
            $\varphi_{prev, j} \leftarrow \varphi_j$,  $\varphi'_{prev,j} \leftarrow \varphi'_j$ \;
            $\varphi_j \leftarrow \textit{expand-frontier}(R_1^{U}, \ldots, R_k^{U}; \ R^U_j)$ \;
            $\varphi'_j \leftarrow \textit{expand-frontier}(R_1^{V}, \ldots, R_j^{V}; \ R^V_j)$\;
            \If{$\varphi_{prev, j} = \varphi_j \: \vee \: \varphi'_{prev,j} = \varphi'_j$}
            {
                \textit{Expandable}$_j$ $\leftarrow$ \textit{False}, \:
                \textbf{continue}\;
            }

            $(\beta_u, \beta_v) \leftarrow $ \textit{find-best-match}$(\varphi_j, \varphi'_j)$ \;

                $R_j^* \leftarrow R_j^* \cup \{(\beta_u, \beta_v)\}$\;  $R_j^{U} \leftarrow R_j^{U} \cup \{\beta_u\}$  $R_j^{L} \leftarrow R_j^{L} \cup \{\beta_v\}$\;
            }

        }
		\normalsize
		\caption{{Maximal matching region construction}}
		\label{algo:maximal-matching-region-algo}
\end{algorithm}

We conclude this section by applying Algorithm~\ref{algo:maximal-matching-region-algo} on our running example. We set $\lambda = 0.5$ and $\tau = 0.5$. From Section~\ref{subsec:BERT-similarity-node-matchings}, $\mathcal{S} = \{(\mathbf{C}_0, \mathbf{C}'_3), (\mathbf{C}_3, \mathbf{C}'_5), (\mathbf{C}_4, \mathbf{C}'_6)\}$. Thus, we construct $3$ maximal matching regions $R_1^*, R_2^*, R_3^*$. We find that the similarity score $\sigma(\mathbf{C}_0, \mathbf{C}'_3) < \tau$, i.e., the pair $(\mathbf{C}_0, \mathbf{C}'_3)$ is invalid. Therefore, $R_1^* = \emptyset$. Further, we obtain $R_2^* = \{(\mathbf{C}_{1}, \mathbf{C}'_{3}), (\mathbf{C}_{3}, \mathbf{C}'_{5})\}$, $R_3^* = \{(\mathbf{C}_{2}, \mathbf{C}'_{4}), (\mathbf{C}_{4}, \mathbf{C}'_{6})\}$. 

\subsubsection*{Recovering analogies from matching regions}
We conclude our running example by interpreting the output of Algorithm~\ref{algo:maximal-matching-region-algo} to recover analogies between the two domains. Consider the matching region
$R_2^*=\{(\mathbf{C}_{1}, \mathbf{C}'_{3}), (\mathbf{C}_{3}, \mathbf{C}'_{5})\}$.
In the vehicle refueling domain, $\mathbf{C}_{1}$ represents an operational scenario satisfying $\{\text{LowFuelDetect}, \text{ArriveAtFuelStation}\}$, with supported actions including $\{\text{Stop car}, \text{Switch off engine}, \break \ldots, \text{Depart Fuel Station}\}$. Its counterpart $\mathbf{C}'_{3}$ in the vehicle oil change domain satisfies $\{\text{Oil Change Required}, \break \text{Arrive at Auto Station}, \text{Drain and Replace Filter}\}$, with supported actions $\{\text{Open hood and remove cap}, \text{Put funnel into } \break \text{oil pipe}, \ldots, \text{Depart Auto Repair Store}\}$. Thus, Algorithm~\ref{algo:maximal-matching-region-algo} identifies a shared procedural pattern across the two maintenance processes: introducing fuel into the fuel tank corresponds to introducing engine oil into the oil reservoir.

Similarly, $(\mathbf{C}_{3},\mathbf{C}'_{5})$ captures the subsequent completion stage. Specifically, $\mathbf{C}_{3}$ and $\mathbf{C}'_{5}$ represent scenarios in which all required stages have been completed. Both concepts support the actions $\{\text{Initiate Payment}, \text{Signoff Payment}, \text{Depart}\}$, revealing a shared procedural pattern: completion of all required stages is followed by payment and departure. Moreover, the refinement ordering is preserved in the recovered analogy, with $\mathbf{C}_{3}\preceq\mathbf{C}_{1}$ and $\mathbf{C}'_{5}\preceq\mathbf{C}'_{3}$, indicating that the corresponding completion scenarios occupy consistent positions in the refinement hierarchies of both domains. Thus, lattice matching identifies analogies that map not only corresponding scenarios and actions, but also preserve the refinement structure underlying each domain.
\section{Case Study}~\label{sec:CaseStudy}
In this section, we apply our method to a case study inspired by safety-critical software certification~\cite{RTCADO178C, ISO26262}. In particular, while DO-178C standard emphasizes rigorous avionics software assurance, ISO 26262 focuses on functional safety and hazard mitigation for automotive software; identifying common patterns across certification processes governed by these complementary standards may provide insights into process knowledge with potential applicability across domains. Accordingly, we define simplified abstractions of DO-178C-based aircraft yoke control certification process as the source domain and an ISO 26262-based automotive steering control certification process as the target domain.

\begin{figure}
    \centering
    \includegraphics[width=0.85\linewidth]{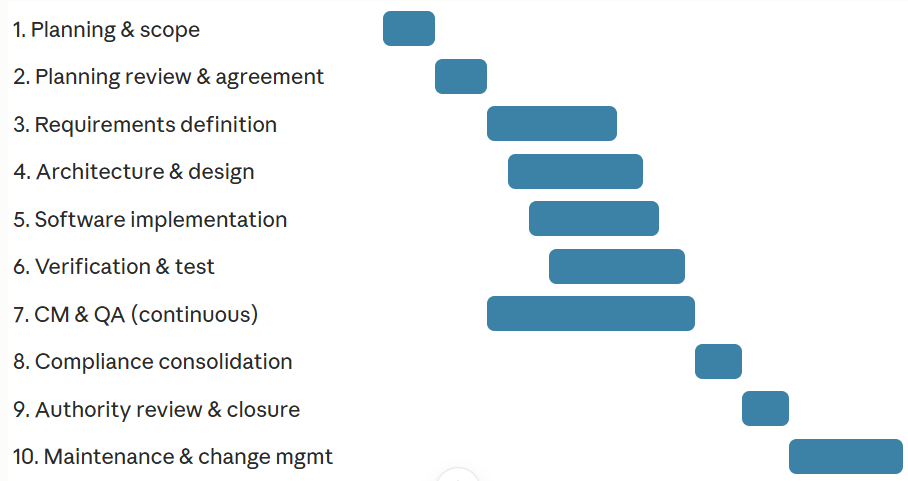}
    \caption{Illustration of the DO 178C-based software certification process and its lattice model.}
    \label{fig:DO-178C-panel}
\end{figure}

\begin{figure}
    \centering
    \includegraphics[width=0.85\linewidth]{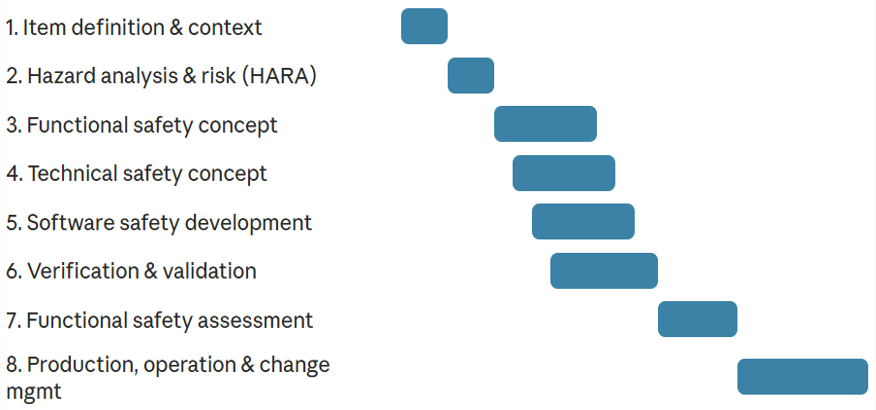}
    \caption{Illustration of the ISO 26262-based software certification process and its lattice model.}
    \label{fig:ISO-26262-panel}
\end{figure}

Figures~\ref{fig:DO-178C-panel} and~\ref{fig:ISO-26262-panel} represent the certification processes using Gantt charts, where blue bars indicate the temporal progression and duration of each stage. Each stage consists of multiple procedural steps; for example, the \emph{Requirements definition} stage in the yoke control software certification process includes the development, allocation, and validation of software requirements and their traceability to system-level inputs.
Following the approach in Section~\ref{sec:LLMs-for-distiling}, we extract object--attribute incidence relations from the stages and associated activities, and transform them into source and target concept lattices using the Python library \texttt{fcapy}~\cite{fcapy}. The DO-178C-based process yields a lattice with 37 nodes and 45 procedural steps, spanning activities from software level determination (DAL A) based on system safety assessment to final signoff and certification record preservation. The ISO~26262-based process yields a lattice with 20 nodes and 51 steps, spanning activities from item definition, system boundary specification to preservation of design and verification artifacts.

\begin{figure}
    \centering
    \includegraphics[width=\linewidth]{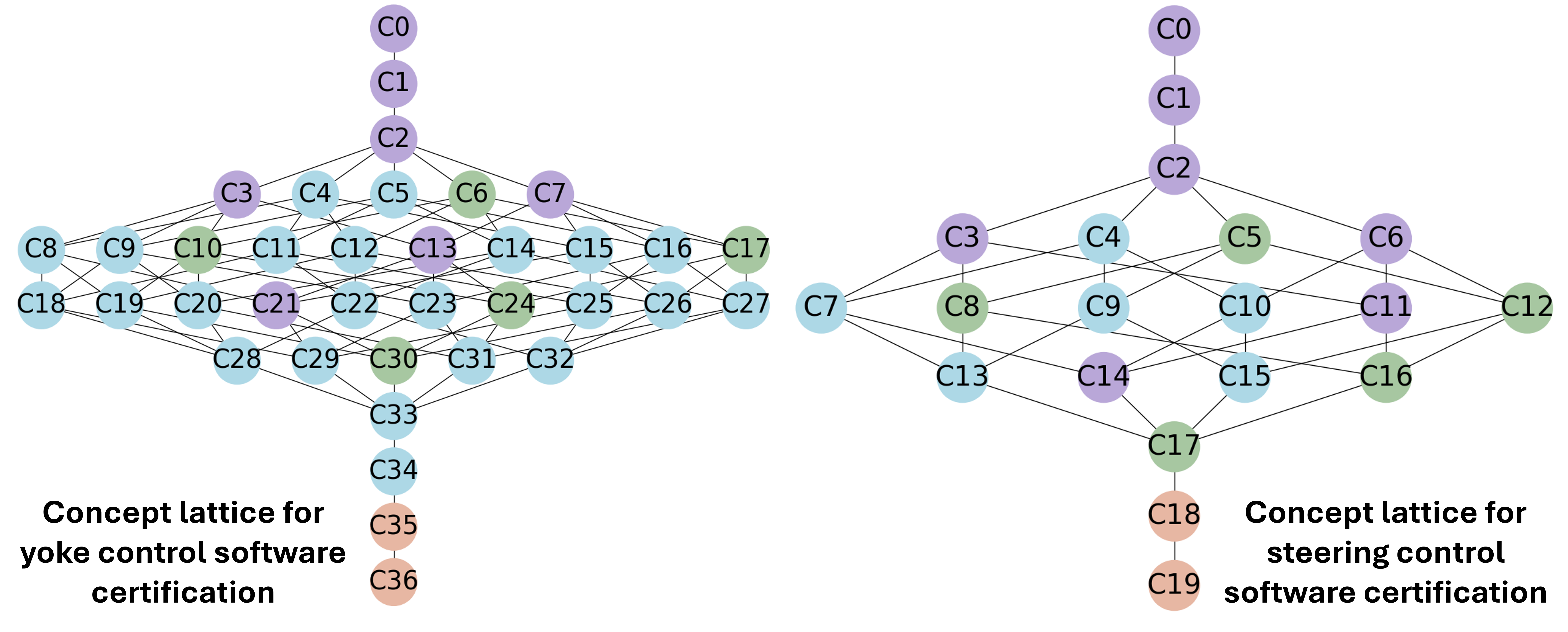}
    \caption{Concept lattices and matching regions for the DO-178C and ISO 26262-based software certification processes.}
    \label{fig:lattices-do-178-iso-26262}
\end{figure}

We begin identifying analogous patterns in these processes, by first identifying the set of seed correspondences. As illustrated in Section~\ref{subsec:BERT-similarity-node-matchings}, we resort to the cosine similarity computed with the pre-trained sentence-BERT model \texttt{all-mpnet-base-v2}~\cite{devlin2019bert, fcapy}, which leads to the set of seed pairs $\mathcal{S} = \{(\mathbf{C}_{13}, \mathbf{C}'_{11}), (\mathbf{C}_{24}, \mathbf{C}'_{16}), (\mathbf{C}_{36}, \mathbf{C}'_{19})\}$. Consequently, we initialize $3$ matching regions $R_1, R_2, R_3$ around each seed pair, as shown in Figure~\ref{fig:lattices-do-178-iso-26262}. 
We construct maximal matching regions $R_1^*,R_2^*,R_3^*$ rooted at the respective seed pairs using Algorithm~\ref{algo:maximal-matching-region-algo}. We choose $\lambda=0.7$ and $\tau=0.6$ to emphasize greater structural  alignment between the two domains. The algorithm produces the maximal matching regions $R_1^*=\{(\mathbf{C}_{0},\mathbf{C}'_{0}),(\mathbf{C}_{1},\mathbf{C}'_{1}),(\mathbf{C}_{3},\mathbf{C}'_{3}),(\mathbf{C}_{7},\mathbf{C}'_{6}),(\mathbf{C}_{2},\mathbf{C}'_{2}), \break (\mathbf{C}_{21},\mathbf{C}'_{14}),  (\mathbf{C}_{13},\mathbf{C}'_{11})\}$ (purple nodes in Figure~\ref{fig:lattices-do-178-iso-26262}),
$R_2^*=\{(\mathbf{C}_{10},\mathbf{C}'_{8}),(\mathbf{C}_{6},\mathbf{C}'_{5}),(\mathbf{C}_{30},\mathbf{C}'_{17}),(\mathbf{C}_{24},\mathbf{C}'_{16}),(\mathbf{C}_{17},\mathbf{C}'_{12})\}$ (green nodes), and
$R_3^*=\{(\mathbf{C}_{36},\mathbf{C}'_{19}),(\mathbf{C}_{35},\mathbf{C}'_{18})\}$ (orange nodes). The blue nodes represent unmatched concepts that do not belong to any matching region.

We interpret the matching regions as recovered analogies. Consider $R_1^*$, which captures a hierarchical correspondence between the two certification processes by aligning analogous concepts across progressively refined stages. The seed pair $(\mathbf{C}_{0},\mathbf{C}'_{0})$ identifies the correspondence between pre-certification activities in the yoke control software and steering control software certification processes. These nodes are respectively refined by $\mathbf{C}_{1}$ and $\mathbf{C}'_{1}$, i.e., they map software certification planning in DO-178C to item definition and functional context establishment in ISO~26262 after completion of the initial preparation stages. Subsequent matched pairs extend this correspondence to later activities while preserving refinement structure.

The most refined correspondence, $(\mathbf{C}_{21},\mathbf{C}'_{14})$, captures the culmination of the recovered analogy. In the avionics software certification process, this concept represents the completion of software certification planning, certification plan review and agreement, software architecture and design, configuration management, and quality assurance activities, leading to software implementation. In the automotive domain, the corresponding concept captures completion of item definition, hazard analysis and risk assessment, technical safety concept development, system-level design, and functional safety concept development, leading to safety-critical software development. Thus, $R_1^*$ recovers a shared procedural pattern that progresses from preparatory activities toward software development, while maintaining refinement consistency across both domains.
\section{Conclusions and Future Work}~\label{sec:conclusions}
We introduced a neurosymbolic analogical reasoning method for process knowledge transfer. The method extracts formal contexts from natural language using LLMs, constructs concept lattices, and identifies analogies through graph matching. Unlike purely semantic approaches, our method preserves both point-wise correspondences and refinement ordering across domains. A case study on safety-critical certification processes demonstrates the ability to recover interpretable analogical regions capturing shared procedural domains. These correspondences provide a basis for future domain-specific analyses of process dependencies and potential knowledge reuse across related safety-critical systems. %

\bibliographystyle{IEEEtran}
\bibliography{biblio}

\end{document}